\documentclass[twocolumn]{aastex701}

\usepackage{graphicx}
\usepackage{multirow}
\usepackage{amsmath,amssymb,amsfonts}
\usepackage{amsthm}
\usepackage{mathrsfs}
\usepackage{xcolor}
\usepackage{xspace}
\usepackage[T1]{fontenc}
\usepackage{lineno}
\usepackage{comment}
\usepackage{placeins}
\usepackage{booktabs}

\newcommand{\Me}{\ensuremath{M_{\oplus}}\xspace}

\newcommand{\Mj}{\ensuremath{M_{\rm{Jup}}}\xspace}

\newcommand{\Msun}{\ensuremath{M_{\odot}}\xspace}

\newcommand{\vsini}{\ensuremath{v \sin i}\xspace}

\newcommand{\ucsb}{Department of Physics, University of California, Santa Barbara, CA 93106, USA}

\begin{document}

\title{Unifying the Compositions and Dynamics of Directly Imaged Planets and Brown Dwarfs:\\ Evidence for Two Underlying Populations}

\correspondingauthor{Jerry Xuan}
\email{jxuan@ucsb.edu}

\author[0000-0002-6618-1137]{Jerry W. Xuan}
\altaffiliation{51 Pegasi b Fellow}
\affiliation{\ucsb}
\email{jxuan@ucsb.edu}

\author[0000-0003-2649-2288]{Brendan P. Bowler}
\affiliation{\ucsb}
\email{bpbowler@ucsb.edu}

\received{2026 December 1}
\accepted{2026 December 21}

\begin{abstract}
The chemical compositions of directly imaged planets and brown dwarfs record their accretion history during formation, while their orbital properties trace formation conditions and subsequent dynamical evolution. Here, we combine atmospheric carbon abundances, orbital eccentricities, minimum stellar obliquities, mass ratios ($q$), and semimajor axes ($a$) for 25 directly imaged companions spanning masses of $3$--$90~\Mj$ and $a=9$--$240$ au. Using a hierarchical Bayesian mixture model, we test whether these five properties trace distinct underlying populations without preselecting on any particular variable. We find that the Bayesian evidence favors two populations over both one and three population models by factors of $\approx980$ and $\approx3$, respectively. The inferred mass ratio distributions of the two populations intersect near $q\sim1\%$. The lower mass-ratio companions (giant planets) have enhanced atmospheric carbon abundances relative to their host stars ($\Delta[\mathrm{C/H}]=0.52\pm0.07$ dex) and preferentially low eccentricities and minimum stellar obliquities, similar to Jupiter. In contrast, the higher mass-ratio population (brown dwarf companions) has nearly stellar carbon abundances ($\Delta[\mathrm{C/H}]=0.08\pm0.10$ dex) and a broader eccentricity distribution, resembling stellar binaries. We interpret these differences as evidence for two underlying populations, one planet-like and one star-like, consistent with formation through core accretion and gravitational fragmentation, respectively. As more exoplanets with Jupiter- and Saturn-like masses and separations are characterized, this framework can be extended to search for substructure within the planet-like population, potentially incorporating properties such as age, planet multiplicity, and stellar multiplicity.
\end{abstract}


\section{Introduction} 
High-contrast imaging has revealed a broad and diverse population of giant planets and brown dwarfs spanning more than two orders of magnitude in both mass and orbital separation ($\sim0.3$--$80~\Mj$, $\sim3$--$10{,}000$ au; see reviews by \citealt{bowler_imaging_2016} and \citealt{Currie_review_2023}). Long-term astrometric monitoring has started to reveal the orbital inclinations and eccentricities of the closer-in subset of this population \citep[e.g.][]{bowler_Populationlevel_2020, Brandt2021, DoO2023}, whereas ground-based high-resolution spectroscopy and JWST are providing new insights into their atmospheric compositions \citep[e.g.][]{Zhang2024a, Xuan2024b, Xuan2026, Hinkley2026}. These chemical and dynamical measurements can help distinguish between the proposed formation pathways of long-period giant planets and brown dwarfs, broadly grouped into two categories: core accretion and gravitational fragmentation. 

Core accretion builds on models originally developed to explain the giant planets in the Solar System \citep{Mizuno1980, Stevenson1982, pollack_formation_1996}. In the classic picture, a solid core of $\sim10~\Me$ accretes gas from the circumstellar disk. When the envelope outweighs the core, gas accretion enters a runaway phase and forms a gas giant like Jupiter (see review by \citealt{PlanetFormation2023}). Core accretion is thought to take place on a few Myr timescales, and must be complete before the gaseous circumstellar disk disperses \citep{Haisch2001, Mamajek2009}. Recent developments include pebble accretion, in which gas drag facilitates the capture of mm- to cm-sized solids and can enable rapid core growth even at wide orbital separations \citep{lambrechts_rapid_2012}. Pebble accretion may be particularly important for directly imaged planets \citep{Gurrutxaga2024}, many of which orbit beyond $10$ au from their stars. 

Under core accretion, accretion of solids and possible core erosion enrich giant planet atmospheres with metals. However, the degree of atmospheric enrichment depends on how heavy elements are distributed and mixed within the planet. Jupiter provides an example: its atmosphere is enriched by $\sim3\times$ solar in several heavy elements \citep{Owen+99, Wong2004}, while interior models infer that heavy elements are unevenly distributed throughout the planet \citep[e.g.][]{Wahl2017,Miguel2022,Militzer2022}. Such models generally infer $\sim20$--$45~\Me$ of heavy elements in total \citep[e.g.][]{Debras2019, Howard2023, Sur2025}, indicating substantial bulk enrichment despite uncertainties in their distribution. Although interpreting individual atmospheric abundances is non-trivial, comparing them across a population, alongside dynamical properties, may help identify trends associated with formation.

Gravitational fragmentation instead operates as a top-down process, in which self-gravitating gas becomes unstable and fragments into clumps. This can occur in molecular clouds or massive circumstellar disks \citep[e.g.][]{boss_giant_1997,Bate2012}, producing brown dwarfs as well as binary and multiple star systems (see review by \citealt{Offner2023}). In contrast to core accretion, gravitational fragmentation occurs rapidly on timescales of $\sim0.1$--$0.5$ Myr \citep{Offner2023}. Companions formed through fragmentation are generally expected to have chemical compositions similar to their host stars \citep{Helled2010}, as observed for stellar binaries \citep[e.g.][]{hawkins_Identical_2020}. However, disk fragmentation models also allow for heavy-element enrichment \citep{Boley2011} or super-stellar atmospheric C/O ratios \citep{Boss2026}.

In recent years, improved measurements of the atmospheric compositions, orbital characteristics, and demographics of long-period giant planets and brown dwarfs have revealed empirical trends that suggest two underlying populations. Using an ensemble of orbital eccentricity measurements, \citet{bowler_Populationlevel_2020} showed that directly imaged giant planets (defined there as companions with $m<15~\Mj$) have more circular orbits than brown dwarf companions ($15$–$75~\Mj$), a difference that persists when the sample is instead divided at a mass ratio of $\sim1\%$. Subsequent studies found broadly consistent trends, although for small samples the inferred eccentricity distributions can be sensitive to the adopted hyperpriors \citep{Nagpal2023} and the specific choice of mass cut \citep{DoO2023}. More recently, using VLTI/GRAVITY astrometry and an expanded sample of 73 companions, \citet{Roberts2026} recovered distinct eccentricity distributions that are robust to the choice of hyperprior. Another dynamical tracer, the stellar obliquity, shows hints of a similar dichotomy: giant planets tend to have small minimum stellar obliquities, consistent with spin--orbit alignment \citep{Bowler2023, Sepulveda2024, Balmer2026}, whereas brown dwarf companions show a wider scatter in minimum stellar obliquities ranging from alignment to misalignment \citep{Bowler2023}. From high-resolution spectroscopy, \citet{Hsu2026} showed that the spin rates of giant planets, normalized by the breakup velocity, are faster than those of brown dwarf companions, which typically spin at $\sim10\%$ of breakup \citep{Bryan2018, xuan_Rotation_2020}. The transitions in the eccentricity, obliquity, and spin distributions are all consistent with a mass ratio of around $1\%$. 

Intriguingly, the trends in the orbital characteristics and spins are paralleled by differences in atmospheric compositions. As a population, massive substellar companions (mass ratio $q\gtrsim1\%$) generally show stellar-like carbon and oxygen abundances, as well as $\rm ^{12}C/^{13}C$ isotopic ratios \citep[e.g.][]{Xuan2024b, GonzalesPicos2025, GWang2026}. In contrast, JWST studies show that directly imaged giant planets have elevated atmospheric metallicities \citep{Madurowicz2025, Balmer2025b}, and that both volatile (C, O, N) and refractory (S) elements are enriched \citep{Ruffio2026, Xuan2026, Xuan2026a}. The degree of atmospheric metal enrichment observed is similar to that of Jupiter and the bulk metallicities of transiting gas giants \citep{Chachan2025b}. 

Here, we combine the chemical abundances and dynamical properties of directly imaged planets and brown dwarfs to test whether these complementary tracers point to the same underlying populations. We compile a sample of 25 companions with constraints on orbital eccentricity, stellar obliquity, atmospheric carbon abundance ([C/H]), mass ratio, and semimajor axis. [C/H] is the logarithmic ratio of carbon to hydrogen relative to the solar value, and is typically measured for directly imaged planets and brown dwarfs by modeling their near-infrared emission spectra with atmospheric retrievals or self-consistent model grids \citep[e.g.][]{molliere_Retrieving_2020}. Using a hierarchical Bayesian mixture model, we infer the underlying distributions of these properties and compare mixture models with one, two, and three components. We then examine whether the inferred populations have chemical and dynamical characteristics consistent with expectations for planet-like and star-like formation pathways.

\section{Population Analysis of Chemical and Dynamical Patterns}\label{sec:population}
For the population analysis, we use a hierarchical Bayesian mixture model, building on previous analyses of eccentricity distributions \citep[e.g.][]{Hogg2010,bowler_Populationlevel_2020,Morgan2026}. The model considers five companion properties: orbital eccentricity ($e$), semimajor axis ($a$), mass ratio ($q$), minimum stellar obliquity ($\Delta i_{\rm min}$), and companion--host carbon abundance difference ($\Delta[\mathrm{C/H}]$). Following the framework of \citet{Bovy2011}, we account for the heterogeneous measurement uncertainties in our sample (\S~\ref{sec:sample}). Specifically, we approximate the measurement constraints with normal distributions for symmetric uncertainties and asymmetric normal distributions otherwise. The mixture model performs a probabilistic clustering analysis using all five properties jointly, which allows identifying underlying populations and estimating the probability that a given companion belongs to each population. The goal of the analysis is to examine whether the chemical and dynamical properties together reveal distinct clusters of companions that may trace different formation pathways. The model is described in more detail in \S~\ref{sec:mixture_model}. 

We compare models with one, two, and three components to test whether the data favor multiple underlying populations. Core accretion and gravitational fragmentation likely produce companions with different chemical and dynamical properties \citep{PlanetFormation2023, Offner2023} --- more circular and aligned orbits with metal-enriched atmospheres for the former, and more eccentric, potentially misaligned orbits and near-stellar abundances for the latter --- motivating a two-component model. On the other hand, dynamical interactions can excite eccentricities, and late-stage accretion of solids may blur the lines between these populations over time. A single component would indicate that the data do not distinguish separate populations, either because different formation pathways give rise to companions with overlapping observable properties, or because the sample is too small to distinguish them. We also test a third component to allow for additional structure, potentially associated with differences between disk and molecular cloud fragmentation or post-formation dynamical evolution.

\begin{figure}
    \centering
    \includegraphics[width=\linewidth]{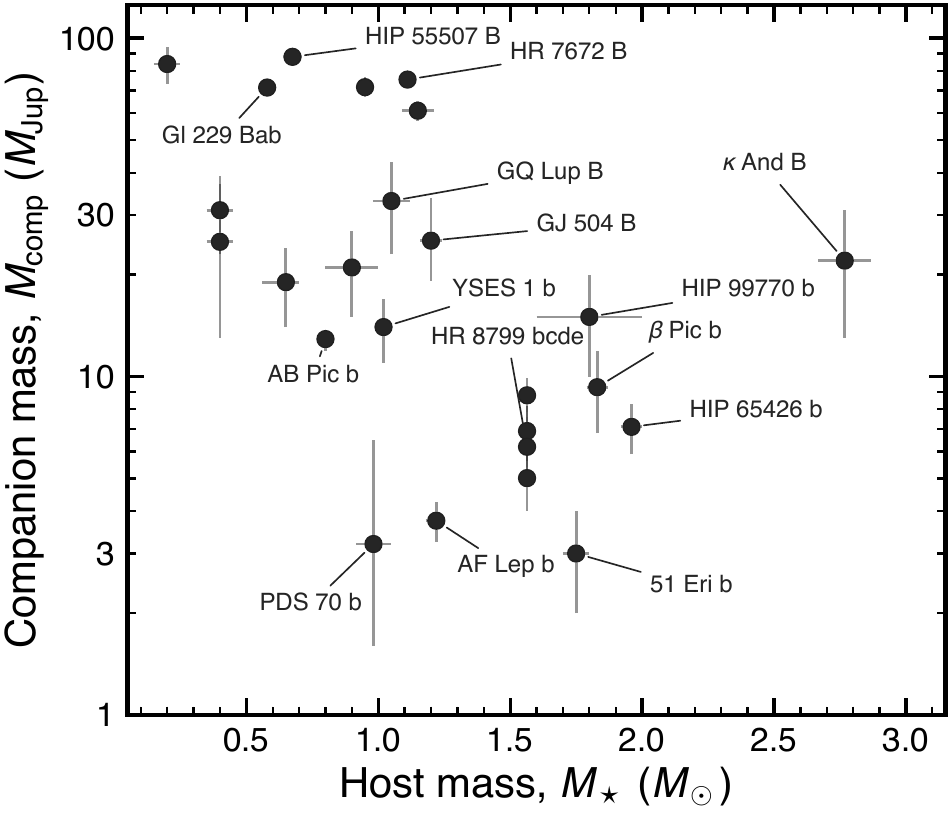}
    \caption{Companion mass as a function of host star mass for the 25 companions in our sample.}
    \label{fig:sample}
\end{figure}

\subsection{Defining the Sample}\label{sec:sample}
We compile directly imaged companions with atmospheric abundance measurements; orbital constraints on eccentricity, inclination, and semimajor axis; and constraints on the host star's spin inclination. We also collect companion and stellar mass estimates to calculate the mass ratio, $q$.  Dynamical masses are available and adopted for eight companions, while the masses of the four HR~8799 planets come from orbital stability constraints (Chavez et al., submitted). The masses for the remaining 13 companions are inferred from evolutionary models. Requiring existing constraints on all five properties yields a sample of 25 companions around 22 stars. We summarize the companion and host star masses of the sample in Fig.~\ref{fig:sample}. 

The sample contains 23 substellar companions and two companions near or above the hydrogen-burning limit (HBL), 1RXS0342+1216 B and HIP 55507 B, with masses of $84\pm11~\Mj$ (model-based) and $88.0^{+3.4}_{-3.2}~\Mj$ (dynamical), respectively \citep{Do2024,Xuan2024}. We include these two objects because the HBL does not itself distinguish formation pathways; gravitational fragmentation within dense filaments and in circumstellar disks can produce both stellar and substellar companions. Furthermore, the HBL is not a universal mass, but depends on composition, rotation, and the adopted interior models \citep{CFernandes2019, Chowdhury2022, Chabrier2023}. The sample also includes the tight brown dwarf binary Gliese 229 Bab, which we treat as a single companion for the analysis using its combined dynamical mass and orbit around the primary star \citep{Xuan2024Nature,Thompson2025}. The literature measurements for all 25 systems are summarized in Table~\ref{tab:sample_inputs}.

\begin{deluxetable*}{lccccccccccl}[p!]
\rotate
\tablecaption{Chemical and Dynamical Properties for the Sample\label{tab:sample_inputs}}
\tabletypesize{\scriptsize}
\setlength{\tabcolsep}{1.25pt}
\tablewidth{0pt}
\tablecolumns{12}
\tablehead{
\colhead{Target} & \colhead{$e$} & \colhead{$\Delta i_{\min}$} &
\colhead{$i_\star$} & \colhead{$i_{\rm orb}$} &
\colhead{$[{\rm C/H}]_{\rm comp}$} & \colhead{$[{\rm C/H}]_\star$} &
\colhead{$\Delta[{\rm C/H}]$} & \colhead{$M_{\rm comp}$} & \colhead{$q$} & \colhead{$a$} & \colhead{Refs.} \\
\colhead{} & \colhead{} & \colhead{(deg)} & \colhead{(deg)} & \colhead{(deg)} &
\colhead{(dex)} & \colhead{(dex)} & \colhead{(dex)} & \colhead{($M_{\rm Jup}$)} & \colhead{(\%)} & \colhead{(au)} & \colhead{}
}
\startdata
51 Eri b & $0.573\pm0.003$ & $26^{+21}_{-14}$ & $53^{+21}_{-14}$ & $152.7\pm0.3$ & $0.66^{+0.07}_{-0.21}$ & $0$ {\scriptsize (BPMG)} & $0.66^{+0.09}_{-0.22}$ & $3\pm1$ & $0.164\pm0.054$ & $9.36\pm0.03$ & 9,23,40,43,50 \\
AF Lep b & $0.013^{+0.024}_{-0.010}$ & $7.5^{+9.7}_{-5.3}$ & $59.8^{+14.1}_{-9.7}$ & $57.5^{+0.6}_{-0.7}$ & $0.46\pm0.07$ & $0$ {\scriptsize (BPMG)} & $0.46\pm0.09$ & $3.75\pm0.50$ & $0.293\pm0.040$ & $8.98^{+0.15}_{-0.08}$ & 3,35,38,51,52,53 \\
HR 8799 b & $0.0041^{+0.0060}_{-0.0028}$ & $6.5^{+13.6}_{-3.5}$ & $28.2^{+13.9}_{-3.1}$ & $22.03^{+0.65}_{-0.70}$ & $0.62^{+0.08}_{-0.09}$ & $0$ {\scriptsize (Columba/Carina)} & $0.62\pm0.10$ & $5.01^{+0.94}_{-1.00}$ & $0.305^{+0.058}_{-0.061}$ & $70.49^{+0.38}_{-0.43}$ & 27,36,49,54 \\
PDS 70 b & $0.17\pm0.06$ & $12.7^{+17.6}_{-9.3}$ & $59^{+18}_{-12}$ & $132.8^{+3.6}_{-3.1}$ & $-0.2^{+0.8}_{-0.5}$ & $0$ {\scriptsize (UCL)} & $-0.2^{+0.8}_{-0.5}$ & $3.2^{+3.3}_{-1.6}$ & $0.31^{+0.32}_{-0.16}$ & $20.8^{+0.6}_{-0.7}$ & 9,20,31,55 \\
HIP 65426 b & $0.55\pm0.19$ & $8.3^{+8.0}_{-5.8}$ & $73^{+10}_{-12}$ & $108.0^{+5.9}_{-3.0}$ & $0.01^{+0.24}_{-0.22}$ & $0$ {\scriptsize (LCC)} & $0.01^{+0.25}_{-0.23}$ & $7.1\pm1.2$ & $0.346\pm0.059$ & $62.2^{+14.7}_{-7.2}$ & 5,25,28,56 \\
HR 8799 c & $0.0160^{+0.0030}_{-0.0032}$ & $3.3^{+12.7}_{-2.6}$ & $28.2^{+13.9}_{-3.1}$ & $26.04^{+0.42}_{-0.39}$ & $0.64^{+0.07}_{-0.08}$ & $0$ {\scriptsize (Columba/Carina)} & $0.64\pm0.09$ & $6.2\pm1.3$ & $0.378^{+0.080}_{-0.079}$ & $42.57^{+0.33}_{-0.29}$ & 27,36,49,54 \\
HR 8799 e & $0.1560^{+0.0026}_{-0.0022}$ & $3.5^{+11.3}_{-2.8}$ & $28.2^{+13.9}_{-3.1}$ & $27.26^{+0.30}_{-0.23}$ & $0.52^{+0.13}_{-0.14}$ & $0$ {\scriptsize (Columba/Carina)} & $0.52^{+0.14}_{-0.15}$ & $6.9\pm1.3$ & $0.421^{+0.080}_{-0.079}$ & $16.16\pm0.10$ & 27,36,49,57 \\
$\beta$ Pic b & $0.119\pm0.008$ & $5.0^{+6.5}_{-4.1}$ & $84.0^{+4.2}_{-6.5}$ & $88.94\pm0.02$ & $0.23^{+0.16}_{-0.12}$ & $0$ {\scriptsize (BPMG)} & $0.23^{+0.17}_{-0.13}$ & $9.3^{+2.6}_{-2.5}$ & $0.49^{+0.14}_{-0.13}$ & $10.26\pm0.10$ & 10,17,28,39,58,59 \\
HR 8799 d & $0.1166^{+0.0062}_{-0.0066}$ & $4.0^{+13.6}_{-2.8}$ & $28.2^{+13.9}_{-3.1}$ & $24.54^{+0.50}_{-0.57}$ & $0.72^{+0.09}_{-0.10}$ & $0$ {\scriptsize (Columba/Carina)} & $0.72^{+0.10}_{-0.11}$ & $8.8^{+1.1}_{-1.2}$ & $0.536^{+0.069}_{-0.073}$ & $25.80^{+0.19}_{-0.17}$ & 27,36,49,54 \\
$\kappa$ And B & $0.74^{+0.10}_{-0.07}$ & $13.2^{+16.6}_{-9.4}$ & $30.1\pm4.0$ & $139^{+14}_{-19}$ & $-0.07^{+0.30}_{-0.20}$ & $0$ {\scriptsize (Columba?)} & $-0.07^{+0.31}_{-0.21}$ & $22\pm9$ & $0.76\pm0.31$ & $79^{+18}_{-28}$ & 8,9,33,60 \\
HIP 99770 b & $0.37\pm0.03$ & $10.8\pm5.1$ & $9.0^{+1.3}_{-0.7}$ & $160\pm5$ & $0.42\pm0.25$ & $0$ {\scriptsize (Argus?)} & $0.42\pm0.25$ & $15\pm5$ & $0.80\pm0.28$ & $14.7\pm0.4$ & 4,61 \\
YSES 1 b & $0.44^{+0.17}_{-0.18}$ & $11.1^{+10.8}_{-7.4}$ & $78.0^{+7.4}_{-10.9}$ & $90.60^{+1.09}_{-0.99}$ & $0.04\pm0.05$ & $0$ {\scriptsize (LCC)} & $0.04\pm0.07$ & $14\pm3$ & $1.31\pm0.28$ & $146^{+16}_{-10}$ & 6,26,37 \\
AB Pic b & $0.54^{+0.32}_{-0.28}$ & $23^{+11}_{-14}$ & $59.5^{+14.0}_{-8.5}$ & $95.2^{+8.3}_{-6.5}$ & $0.60\pm0.08$ & $0$ {\scriptsize (Columba/Carina)} & $0.60\pm0.09$ & $12.9^{+0.3}_{-1.0}$ & $1.540^{+0.036}_{-0.119}$ & $237^{+115}_{-55}$ & 9,16,21,41,62 \\
GJ 504 B & $0.22^{+0.11}_{-0.17}$ & $20.3^{+10.4}_{-7.7}$ & $18.46^{+0.85}_{-0.79}$ & $141.3^{+7.5}_{-10.6}$ & $0.67\pm0.13$ & $0.27\pm0.05$ & $0.40\pm0.14$ & $25.2^{+8.4}_{-6.0}$ & $2.01^{+0.66}_{-0.48}$ & $41.3^{+4.0}_{-10.0}$ & 2,8,9,63 \\
GSC 06214-00210 B & $0.66^{+0.28}_{-0.15}$ & $18^{+13}_{-11}$ & $48.3^{+11.4}_{-7.0}$ & $114.3^{+8.9}_{-12.1}$ & $0.18^{+0.33}_{-0.30}$ & $0$ {\scriptsize (Upper Sco)} & $0.18^{+0.33}_{-0.31}$ & $21\pm6$ & $2.23\pm0.68$ & $230^{+70}_{-105}$ & 9,24,33,64 \\
ROXs 12 B & $0.36^{+0.29}_{-0.24}$ & $36^{+22}_{-21}$ & $82.3^{+5.4}_{-7.7}$ & $134^{+22}_{-19}$ & $-0.27^{+0.26}_{-0.22}$ & $0$ {\scriptsize ($\rho$ Oph/Upper Sco)} & $-0.27^{+0.26}_{-0.23}$ & $19\pm5$ & $2.79^{+0.83}_{-0.77}$ & $240^{+130}_{-70}$ & 7,9,12,33,65,66 \\
GQ Lup B & $0.347^{+0.099}_{-0.090}$ & $8.5^{+7.1}_{-5.8}$ & $41.0^{+9.7}_{-6.1}$ & $48.2^{+3.7}_{-4.9}$ & $0.43^{+0.20}_{-0.22}$ & $0$ {\scriptsize (Lupus)} & $0.43^{+0.21}_{-0.23}$ & $33\pm10$ & $3.00\pm0.93$ & $97.7^{+8.9}_{-7.1}$ & 9,29,33,67 \\
HD 984 B & $0.586\pm0.038$ & $10.0^{+9.9}_{-7.1}$ & $74\pm10$ & $115.00^{+1.10}_{-0.89}$ & $-0.62\pm0.05$ & $0.06\pm0.07$ & $-0.68\pm0.09$ & $61\pm4$ & $5.06\pm0.42$ & $22.5^{+2.5}_{-2.3}$ & 9,13,15,41,47,68 \\
2M0122$-$2439 b & $0.895^{+0.073}_{-0.244}$ & $8.6^{+8.2}_{-6.2}$ & $85.9^{+4.1}_{-2.0}$ & $103.4^{+7.7}_{-9.2}$ & $-0.27^{+0.34}_{-0.22}$ & $0$ {\scriptsize (AB Dor)} & $-0.27^{+0.35}_{-0.23}$ & $25\pm12$ & $6.0^{+3.1}_{-2.8}$ & $43^{+33}_{-13}$ & 9,33,45,69 \\
HR 7672 B & $0.4683^{+0.0032}_{-0.0031}$ & $8.5^{+14.7}_{-6.0}$ & $74^{+11}_{-15}$ & $97.73\pm0.31$ & $-0.17\pm0.05$ & $-0.02\pm0.05$ & $-0.15\pm0.07$ & $75.39\pm0.67$ & $6.48\pm0.11$ & $16.88\pm0.10$ & 9,22,32,70 \\
HD 19467 B & $0.50^{+0.10}_{-0.08}$ & $14^{+18}_{-10}$ & $56^{+18}_{-11}$ & $134.7^{+11.7}_{-6.9}$ & $0.17\pm0.05$ & $-0.09\pm0.05$ & $0.26\pm0.07$ & $71.6^{+5.3}_{-4.6}$ & $7.20^{+0.55}_{-0.49}$ & $46.9^{+11.0}_{-7.4}$ & 9,18,19,48,71 \\
CD$-$35 2722 B & $0.94\pm0.03$ & $25^{+18}_{-15}$ & $54.0^{+8.1}_{-5.7}$ & $149^{+17}_{-14}$ & $0.27^{+0.14}_{-0.13}$ & $-0.16\pm0.25$ & $0.43\pm0.29$ & $31\pm8$ & $7.4\pm2.1$ & $241^{+85}_{-130}$ & 8,9,30,72 \\
Gliese 229 B(ab) & $0.736^{+0.014}_{-0.011}$ & $31.7^{+7.7}_{-11.5}$ & $79.4^{+7.4}_{-11.3}$ & $47.7^{+2.5}_{-2.9}$ & $-0.04\pm0.05$ & $-0.02\pm0.06$ & $-0.02\pm0.08$ & $71.4\pm0.6$ & $11.77\pm0.17$ & $42.9^{+3.0}_{-2.4}$ & 9,11,34,42,73,74 \\
HIP 55507 B & $0.40\pm0.04$ & $14.3^{+10.6}_{-9.8}$ & $69^{+15}_{-20}$ & $119.3\pm0.7$ & $0.24\pm0.13$ & $-0.02\pm0.09$ & $0.26\pm0.16$ & $88.0^{+3.4}_{-3.2}$ & $12.45^{+0.83}_{-0.82}$ & $37.8^{+3.5}_{-2.7}$ & 9,44,46,75 \\
1RXS0342+1216 B & $0.41^{+0.27}_{-0.08}$ & $15^{+22}_{-11}$ & $68^{+16}_{-22}$ & $83.12^{+0.72}_{-2.19}$ & $0.13^{+0.12}_{-0.11}$ & $0.16\pm0.05$ & $-0.03^{+0.13}_{-0.12}$ & $84\pm11$ & $40\pm11$ & $35.8^{+4.6}_{-4.7}$ & 8,9,14,76 \\
\enddata
\hsize=\textheight
\tablecomments{We list the median and 68\% intervals for each quantity. Stellar spin inclinations are reported between $0^\circ\leq i_\star\leq90^\circ$. To calculate $\Delta i_{\min}$, we use whichever of $i_\star$ and $180^\circ-i_\star$ is closer to the orbital inclination, $i_{\rm orb}$. All abundances use the solar reference from \citet{asplund_Chemical_2009}. Parentheses following the stellar [C/H] values indicate association memberships: BPMG, $\beta$ Pictoris moving group; LCC, Lower Centaurus Crux; UCL, Upper Centaurus Lupus. As described in \S~\ref{sec:sample}, we assume solar abundances for stars in young associations with near-solar metallicities, including $\kappa$ And and HIP 99770, which are candidate members of Columba and Argus, respectively. For host stars assumed to have solar abundances, we adopt an uncertainty of 0.05 dex, not listed in the table. Other host star abundances are taken from the literature.}
\tablerefs{
(1) \citet{asplund_Chemical_2009};
(2) \citet{Baburaj2026b};
(3) \citet{Balmer2025};
(4) \citet{Balmer2026};
(5) \citet{Blunt2023};
(6) \citet{Bohn2020};
(7) \citet{bowler_young_2017};
(8) \citet{bowler_Populationlevel_2020};
(9) \citet{Bowler2023};
(10) \citet{Brandt2021a};
(11) \citet{Brandt2021};
(12) \citet{bryan_searching_2016};
(13) \citet{Costes2024};
(14) \citet{Do2024};
(15) \citet{Franson2022_HD984};
(16) \citet{Gandhi2025};
(17) \citet{GonzalesPicos2026};
(18) \citet{GonzalezPicos2026b};
(19) \citet{Hoch2024};
(20) \citet{Hsu2024_pds};
(21) \citet{Lazzoni2026};
(22) \citet{Li2026};
(23) \citet{Madurowicz2025};
(24) \citet{pearce_gsc_2018};
(25) \citet{Petrus2021};
(26) \citet{Roberts2025};
(27) \citet{Sepulveda2023};
(28) \citet{Sepulveda2024};
(29) \citet{Venkatesan2025};
(30) \citet{GWang2026};
(31) \citet{wang_Constraining_2021};
(32) \citet{wang_Retrieving_2022};
(33) \citet{Xuan2024b};
(34) \citet{Xuan2024d};
(35) \citet{Xuan2026a};
(36) \citet{Xuan2026};
(37) \citet{Zhang2024a};
(38) \citet{Zhang2023};
(39) \citet{Zwintz2019};
(40) \citet{BrownSevilla2023};
(41) \citet{Bernardi2026};
(42) \citet{Thompson2025};
(43) \citet{Balmer2026b};
(44) \citet{Xuan2024};
(45) \citet{Bryan2020};
(46) \citet{Stassun2019};
(47) \citet{Baburaj2025};
(48) \citet{Maire2020};
(49) Chavez et al., submitted;
(50) \citet{Macintosh2015};
(51) \citet{DeRosa2023};
(52) \citet{Mesa2023};
(53) \citet{Franson2023_AFLep};
(54) \citet{Marois2008science};
(55) \citet{keppler_discovery_2018};
(56) \citet{Chauvin2017};
(57) \citet{Marois2010};
(58) \citet{lagrange_probable_2009-1};
(59) \citet{lagrange_giant_2010};
(60) \citet{Carson2013};
(61) \citet{Currie2023};
(62) \citet{chauvin_companion_2005};
(63) \citet{Kuzuhara2013};
(64) \citet{Ireland2011};
(65) \citet{Ratzka2005};
(66) \citet{Kraus2014};
(67) \citet{Neuhauser2005};
(68) \citet{Meshkat2015};
(69) \citet{bowler_planets_2013};
(70) \citet{Liu2002};
(71) \citet{Crepp2014};
(72) \citet{Wahhaj2011};
(73) \citet{Nakajima1995};
(74) \citet{Oppenheimer1995};
(75) \citet{gonzales_TRENDS_2020};
(76) \citet{Bowler2015}.
}
\end{deluxetable*}

For the companions, we use the atmospheric [C/H] as a representative tracer of atmospheric heavy element abundances. The main motivation is that for more than half of the sample, atmospheric abundances are derived from ground-based high-resolution $K$-band spectroscopy \citep[e.g.][]{Xuan2024b, GonzalesPicos2026}. For example, 14 of 25 companions have abundances from analyses of Keck/KPIC and VLT/CRIRES+ data, and most of the remaining come from JWST/NIRSpec spectra \citep[e.g.][]{Xuan2026, Xuan2026a, Baburaj2026b}. Given the effective temperatures of the companions, the $K$-band spectra are primarily sensitive to CO and H$_2$O, and therefore [C/H] and [O/H]. Although a few atmospheric retrieval studies report [M/H] or [Fe/H], the underlying chemistry models often assume a global metallicity scaling such that [C/H] = [Fe/H] and so on, while allowing oxygen to vary through C/O \citep{molliere_Retrieving_2020}. Because the abundance constraints primarily come from carbon- and oxygen-bearing molecules, we use reported [C/H] values when available, or treat the reported [M/H] as [C/H] when the models assume a global metallicity scaling.\footnote{Only 5 companions in the sample (HR 8799 bcd, AF Lep b, and GJ 504 b) have elemental abundance measurements beyond C and O; in these cases, [S/H] was constrained from H$_2$S absorption lines detected in JWST/NIRSpec spectra from $3-5~\mu$m.}

For the analysis, we define a companion--host carbon abundance difference as $\Delta[\mathrm{C/H}]=[\mathrm{C/H}]_{\rm comp}-[\mathrm{C/H}]_\star$, which traces the relative heavy element enrichment (or lack thereof) of the companion compared to the star. We use the same solar reference \citep{asplund_Chemical_2009} for both quantities. Most stars in the sample are in young associations, and following previous work \citep{Xuan2026}, we adopt solar abundances as a proxy for their natal compositions. This choice is motivated by chemical abundance studies of young moving groups and star-forming regions, which generally find solar or near-solar metallicities \citep[e.g.][]{Santos2008,VianaAlmeida2009,Biazzo2012,DeSilva2013, Biazzo2017,Reggiani2024}. For stars with independently measured abundances, we use [C/H] when available and [Fe/H] as a proxy otherwise. In some cases, the reported statistical errors on host or companion abundances are very small, so we adopt a minimum abundance uncertainty of 0.05 dex. 

The true stellar obliquity is the three-dimensional angle between the stellar spin and orbital angular momentum vectors \citep{fabrycky_exoplanetary_2009}. For most systems in our sample, measurements of $\vsini$, $P_{\rm rot}$, and $R_\star$ constrain only the line-of-sight stellar inclination, $i_\star$, which is degenerate with $180^\circ-i_\star$. In the analysis, we therefore use the minimum stellar obliquity, $\Delta i_{\min}$, calculated by selecting whichever of the two possible stellar inclinations is closer to the measured orbital inclination, $i_{\rm orb}$:
\begin{equation}
\Delta i_{\min} = |i_\star-i_{\rm orb}|,
\end{equation}
where $i_\star$ denotes the selected stellar inclination. This quantity provides a lower bound on the true stellar obliquity \citep[e.g.][]{Bowler2023}. 

In the sample, the 25 companions span masses of $\approx3-90~\Mj$, and their host stars span $\approx0.2-2.8~\Msun$. The mass ratios range from $q\approx0.2$--$40\%$ and the semimajor axes cover $a\approx9$--$240$ au. We note that 11 companions have median mass ratios below 1\%, and 14 have mass ratios above 1\%. About half of the sample has semimajor axes between 20 and 80 au. The eccentricities range from nearly circular to $e\approx0.9$, while the $\Delta i_{\min}$ values are generally small, with 19 of the 25 companions having central values below $20^\circ$. The $\Delta[\mathrm{C/H}]$ spans $\pm0.7$ dex. Overall, the sample covers a broad range of chemical and dynamical properties. Some of these properties are subject to sensitivity limits and observational biases, which we discuss in \S~\ref{sec:caveats}.  

\subsection{Population Mixture Model}\label{sec:mixture_model}
We model the underlying distribution of companion properties as a mixture of $K$ components. We denote the five fitted properties ($\Delta[\mathrm{C/H}]$, $e$, $\Delta i_{\min}$, $\log_{10}(a/\mathrm{AU})$, $\log_{10}q$) by $\boldsymbol{x}$. Mass ratio and semimajor axis are fitted in log space since both quantities span broad ranges. For each component $k$, $p_k(\boldsymbol{x})$ describes the joint probability density of these properties, and $w_k$ is the fraction of companions expected to be drawn from that component. The overall probability density is the weighted sum
\begin{equation}
p(\boldsymbol{x})
= \sum_{k=1}^{K} w_k\,p_k(\boldsymbol{x}),
\end{equation}
where $\sum_k w_k=1$. Given our sample size of 25 companions, we consider models with $K=1$, 2, and 3 components. We assume that the five properties are independent within each component, so $p_k(\boldsymbol{x})$ is the product of the five one-dimensional probability densities.

We model eccentricity with a Beta distribution \citep{Kipping2013} and minimum stellar obliquity, $\Delta i_{\min}$, with a half-normal distribution truncated between $0^\circ$ and $90^\circ$. The latter is the positive half of a normal distribution centered at zero, with a scale parameter equal to the standard deviation of the original normal distribution. We adopt normal distributions for $\Delta[\mathrm{C/H}]$, $\log_{10}q$, and $\log_{10}(a/\mathrm{AU})$. Given the broad ranges of $a$ and $q$ in our sample, we adopt normal distributions in log space to describe their multiplicative spread. Potential biases in the inferred distributions of $a$ and $q$ are discussed in \S~\ref{sec:caveats}.

Each component in the mixture model has two Beta shape parameters, one half-normal scale parameter, and a mean and standard deviation for each of the three normal distributions. We also infer the relative fractions of the components, $w_k$. All fitted parameters and their adopted priors are summarized in Table~\ref{tab:priors}. For each companion $i$, we calculate the likelihood of its measured properties under the mixture model,
\begin{equation}
\mathcal{L}_i
= \sum_{k=1}^{K} w_k
  \int p(\boldsymbol{d}_i\mid\boldsymbol{x})\,
       p_k(\boldsymbol{x})\,d\boldsymbol{x},
\end{equation}
where $\boldsymbol{d}_i$ denotes the measurements and $p(\boldsymbol{d}_i\mid\boldsymbol{x})$ is the measurement likelihood for a given set of true properties, $\boldsymbol{x}$. For each component, the integral evaluates how well its underlying distribution, $p_k(\boldsymbol{x})$, agrees with the measurements, accounting for their uncertainties. We then combine the component likelihoods, weighted by their fractions $w_k$, without assigning membership in advance. We multiply the likelihoods across independent systems. For the four HR 8799 planets, we instead calculate their joint likelihood to account for shared uncertainties in the host star's spin inclination and carbon abundance, while allowing each planet to have its own component membership.

We jointly sample all parameters using the nested sampling \citep{Skilling2004} package \texttt{dynesty} \citep{speagle_DYNESTY_2020}. For each companion, we calculate the probability that it was drawn from a specific component, $k$. These ``membership probabilities'' depend on how well the companion's measured properties agree with each component's inferred distribution and on the component fraction, $w_k$. To account for uncertainty in the fitted distributions, we calculate these probabilities for each posterior sample of the model parameters and report the mean membership probabilities.

\begin{figure*}[t!]
    \centering
    \includegraphics[width=\textwidth]{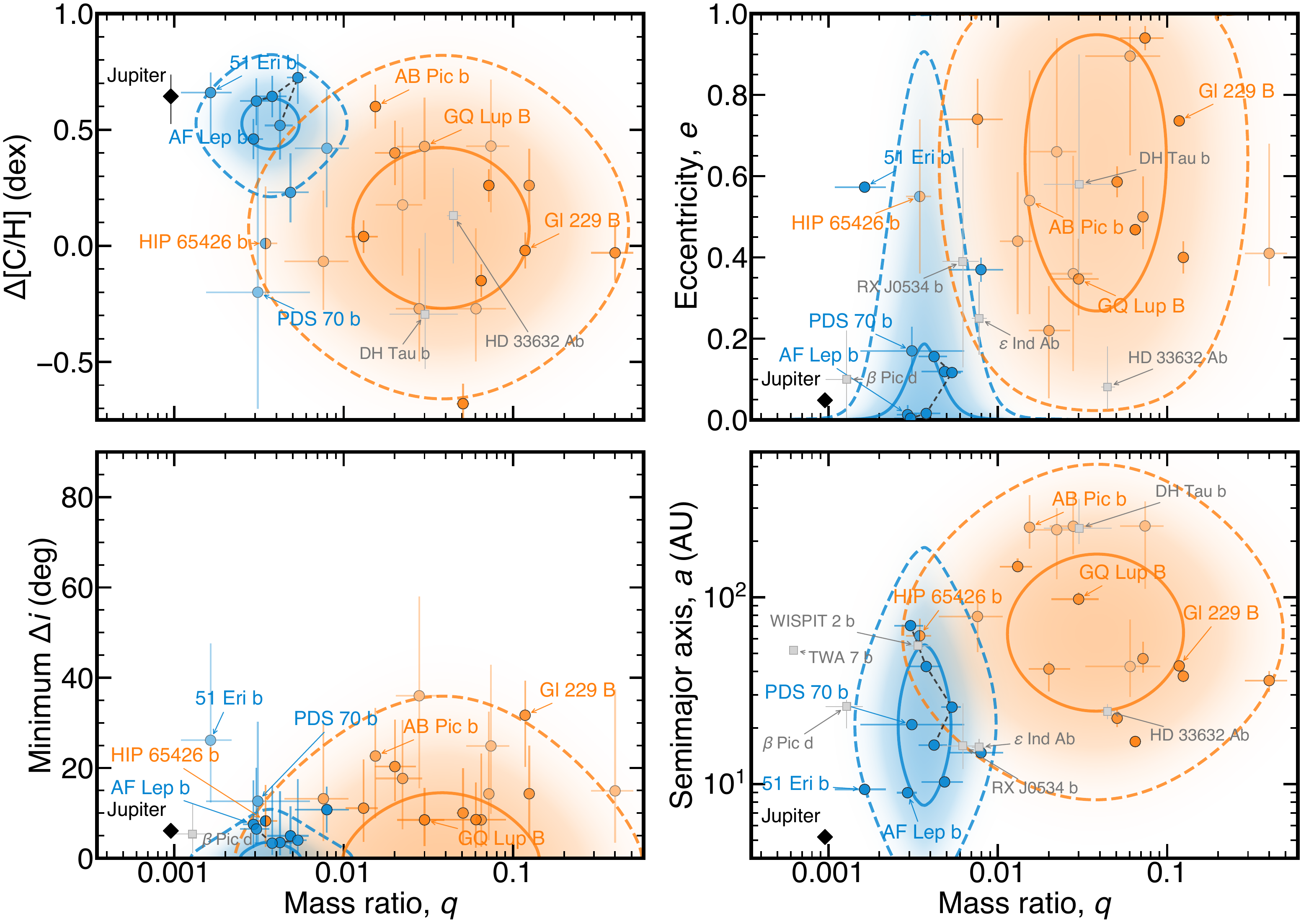}
    \caption{Chemical and dynamical properties of the 25 companions as a function of mass ratio for the $K=2$ model. Each companion is colored by its more probable population membership (blue: planet-like; orange: star-like). HIP 65426 b is shown with a half-blue, half-orange marker to indicate its nearly equal membership probabilities. The color shading shows where companions are expected to lie according to the inferred underlying population distributions, with darker shades indicating higher probability density. These distributions are inferred using all five properties but shown here in 2-D projections. Solid and dashed contours enclose 39.3\% and 86.5\% of each component's probability ($1\sigma$ and $2\sigma$ of a 2-D normal distribution). Blue and orange points are companions included in the fit: the point opacity decreases with increasing uncertainty in the y-axis quantity of each panel. Gray squares are additional companions not included in the fit. The four HR~8799 planets are connected by a gray dashed line. For Jupiter (black diamond), which is not included in the fit, the $\Delta i$ panel shows true stellar obliquity.}
    \label{fig:2d_panels}
\end{figure*}

\begin{deluxetable}{ll}[t!]
\tablecaption{Parameters and Priors of the Mixture Model\label{tab:priors}}
\tabletypesize{\footnotesize}
\tablewidth{\columnwidth}
\tablehead{\colhead{Parameter} & \colhead{Prior}}
\startdata
Component fractions, $\boldsymbol{w}$ & Uniform over $w_k\geq0$, $\sum_k w_k=1$ \\
Beta shape, $\alpha_k$ & $\mathcal{N}(0.69,1)$, restricted to $\alpha_k>0$ \\
Beta shape, $\beta_k$ & $\mathcal{N}(0.69,1)$, restricted to $\beta_k>0$ \\
Mean $\Delta[\mathrm{C/H}]$ & $\mathcal{N}(0,\,1~\mathrm{dex})$ \\
Mean $\log_{10}q$ & $\mathcal{U}(-4,0)$ \\
Mean $\log_{10}(a/\mathrm{AU})$ & $\mathcal{U}(0,3.5)$ \\
Intrinsic $\Delta[\mathrm{C/H}]$ width & $\mathrm{HalfNormal}(0.5\ \mathrm{dex})$ \\
Intrinsic $\log_{10}q$ width & $\mathrm{HalfNormal}(0.75\ \mathrm{dex})$ \\
Intrinsic $\log_{10}(a/\mathrm{AU})$ width & $\mathrm{HalfNormal}(0.75\ \mathrm{dex})$ \\
Half-normal scale, $\sigma_{\Delta i,k}$ & $\mathrm{HalfNormal}(60^\circ)$
\enddata
\tablecomments{$\mathcal{U}$ denotes a uniform distribution with bounds in parentheses, $\mathcal{N}$ denotes a normal distribution with the mean and standard deviation in parentheses, and $\mathrm{HalfNormal}$ denotes a positive half of a zero-mean normal distribution with the standard deviation in parentheses. Priors on the Beta distribution parameters $\alpha_k$ and $\beta_k$ follow recommendations from \citet{Nagpal2023}. We use the same priors for each component $k$ in the mixture model.}
\end{deluxetable}

\begin{figure*}[t!]
    \centering
    \includegraphics[width=\textwidth]{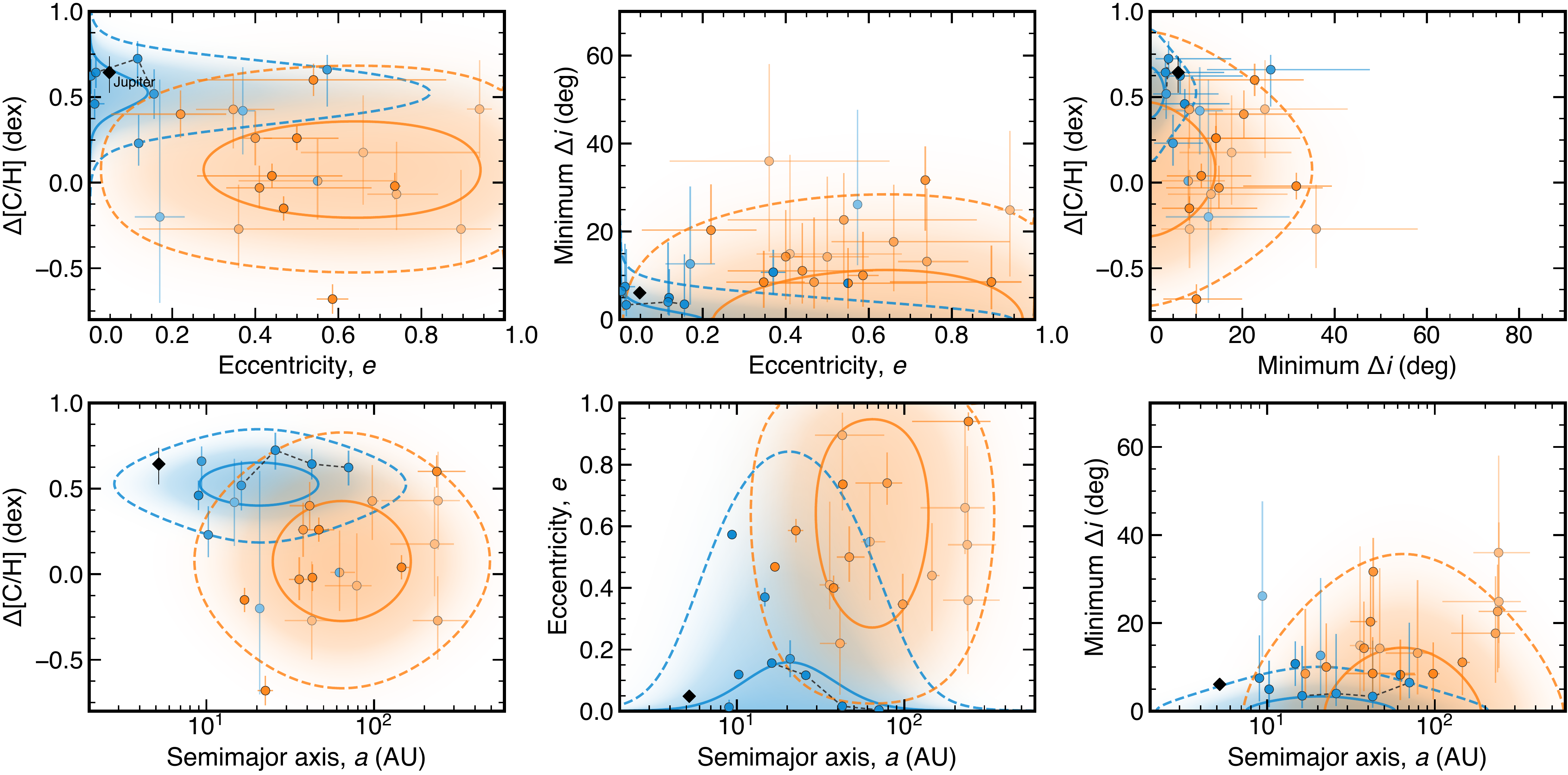}
    \caption{Same as Fig.~\ref{fig:2d_panels}, but for the other six 2-D projections.}
    \label{fig:2d_panels_six}
\end{figure*}

We compare the models with $K=1$, 2, and 3 using their Bayesian evidence from nested sampling. The relative evidence for two models is quantified by their Bayes factor, $B_{21}=Z_2/Z_1$, where $Z_K$ is the evidence for the $K$-component model. A value of $B_{21}>1$ favors two components over one. Based on \citet{Trotta2008}, Bayes factors of $\gtrsim3$, 12, and 150 indicate weak, moderate, and strong evidence, respectively (equivalent to $\ln B\gtrsim1$, 2.5, and 5).

\section{Tests with Simulated Populations}\label{sec:sims}

Before applying the mixture model to the sample of imaged companions, we test its ability to recover two underlying populations using simulated data. We generate four samples, each containing 25 companions drawn from two components with different distributions of $\Delta[\mathrm{C/H}]$, $e$, $\Delta i_{\min}$, $a$, and $q$. In the most separated case, one population has lower mass ratios, enhanced metallicities, and preferentially lower eccentricities and minimum stellar obliquities, while the other has higher mass ratios, stellar-like abundances, and broader eccentricity and obliquity distributions. We then progressively increase the overlap between the two populations by making their distributions more similar in all five properties. The uncertainties are chosen to resemble those of the observed sample. We fit each simulated sample without specifying the true population memberships.

Fig.~\ref{fig:simulation_validation} (Appendix~\ref{app:sims}) shows the four simulated samples in the $\Delta[\mathrm{C/H}]$--$q$ plane. Although only two properties are shown, the model fits all five properties. When the populations are well separated (panel A), the model correctly recovers the two populations and the individual memberships of each object, with strong evidence favoring $K=2$ ($\ln B_{21}=21.6$). Two components remain preferred when the populations partially overlap (panel B), although the evidence decreases to $\ln B_{21}=8.6$. As the populations become more similar (panels C and D), the evidence instead favors $K=1$, with $\ln B_{21}=-1.8$ and $-2.6$, respectively. These tests show that the model can recover two populations from a sample size of 25 companions with measurement uncertainties comparable to those of the observed sample when the chemical and dynamical properties are sufficiently different. However, a preference for $K=1$ does not necessarily mean that only one underlying population exists, especially when the populations overlap substantially.

We also test whether the model can identify a mock third population of carbon-enriched planets on eccentric orbits using a larger simulated sample of 40 companions, shown in Fig.~\ref{fig:k3_mock}.

\section{Application to Directly Imaged Companions}\label{sec:results}
After applying the hierarchical Bayesian mixture model to the observed sample of 25 companions, we find that a two-component model ($K=2$) is favored over a single component model ($K=1$) with a Bayes factor of $B_{21}\approx980$. The preference for two over three components is weaker, with $B_{23}\approx3$. In the $K=3$ model, the higher mass-ratio systems tend to separate into two groups, but the inferred distributions and individual membership probabilities vary between independent runs. This suggests that the third component is not robustly identified. We therefore focus on the $K=2$ model as the simplest description of the sample.  

\subsection{Evidence for Two Underlying Populations}
\begin{figure*}[t!]
    \centering
    \includegraphics[width=\textwidth]{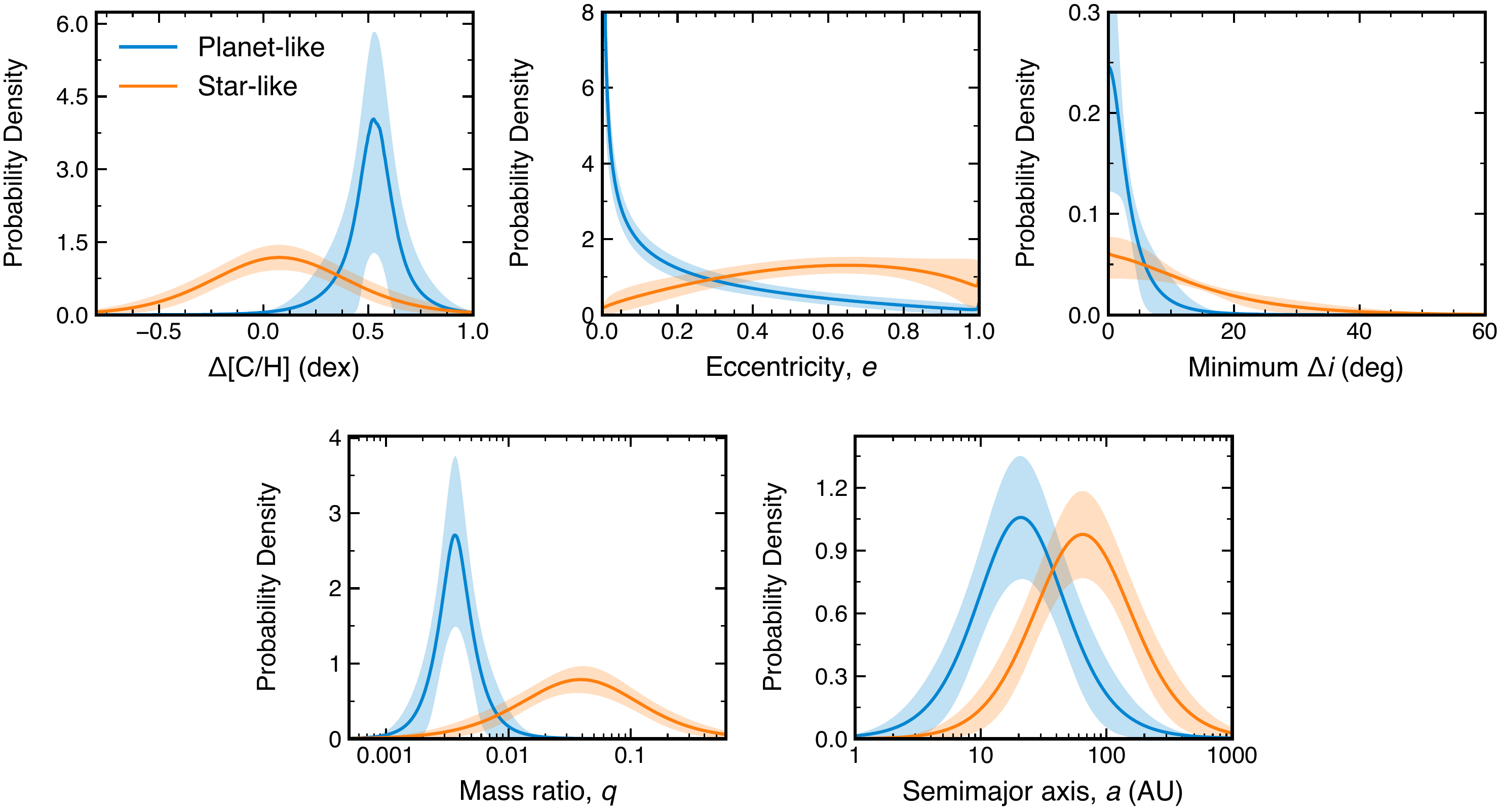}
    \caption{Inferred underlying distributions of the five companion properties for the planet-like (blue) and star-like (orange) populations in the $K=2$ model. Solid curves show the mean distributions from the posterior samples, while shaded regions show the 68\% credible intervals at each value, which reflect uncertainty in the inferred distributions.}
    \label{fig:marginals}
\end{figure*}

The two-component model identifies a lower mass-ratio component with enhanced [C/H] and a higher mass-ratio component with approximately stellar abundances. The 2D distributions are shown in Fig.~\ref{fig:2d_panels}, whereas the 1D marginal distributions are in Fig.~\ref{fig:marginals}. The underlying $\Delta[\mathrm{C/H}]$ distributions are centered at $0.52\pm0.07$ dex and $0.08\pm0.10$ dex for the two components, respectively. The lower mass-ratio component also favors lower eccentricities, smaller minimum stellar obliquity, and smaller semimajor axes. Given their chemical and dynamical characteristics, we refer to the two components as the ``planet-like'' and ``star-like'' populations, respectively. The inferred distributions overlap substantially in several properties, particularly semimajor axis and minimum stellar obliquity. Interestingly, the mass ratio distributions intersect near $q\sim1\%$, similar to the transition between giant planets and brown dwarf companions inferred from previous studies of individual properties \citep{bowler_Populationlevel_2020, Hsu2026}, and close to the mass-ratio desert identified in demographic studies \citep{Thompson2026, VanZandt2026}. 

Our model assigns individual membership probabilities to each companion by comparing its five measured properties to the inferred model distributions of the two components (Appendix~\ref{app:memberships}; Fig.~\ref{fig:memberships}). The planet-like component includes well-studied giant planets such as AF Lep b, HR~8799 bcde, and 51 Eri b, whereas the star-like component includes massive brown dwarf companions such as HD 984 B, HR 7672 B, and Gliese 229 Bab. All 12 companions in our sample with median mass ratios above $2\%$ have star-like membership probabilities over $96\%$ (see Fig.~\ref{fig:memberships}). Among the planet-like companions, 51 Eri b has a membership probability of 0.88 despite its high eccentricity and relatively large $\Delta i_{\rm min}$. In contrast, HIP 65426 b has the most ambiguous membership, with nearly equal probabilities of belonging to the planet-like (0.49) and star-like (0.51) components. Its stellar-like [C/H] reported by \citet{Petrus2021} and relatively high orbital eccentricity ($0.55\pm0.19$; \citealt{Blunt2023}) favor the star-like component, whereas its low mass ratio, $q=(3.5\pm0.6)\times10^{-3}$, favors the planet-like component. Independent confirmation of its reported $\rm [C/H] = 0.01^{+0.24}_{-0.22}$ and more precise constraints on its eccentricity would be valuable.

\subsection{Assessing the Importance of Each Property}
\begin{figure}
    \centering
    \vspace*{10pt}
    \includegraphics[width=0.45\textwidth]{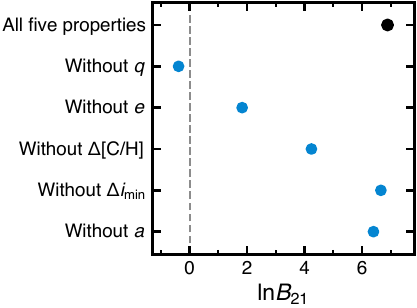}
    \caption{The preference for two components over one depends strongly on including the mass ratio ($q$). The black point shows the log Bayes factor $\ln B_{21}=\ln(Z_2/Z_1)$ for the fiducial fit using all five properties. Blue points show the results of refitting the $K=1$ and $K=2$ models to the same 25 companions after excluding each property in turn. The dashed line marks equal evidence, with positive values favoring $K=2$.}
    \label{fig:loo}
\end{figure}

To assess which of the five input properties contribute most to the preference for two components, we re-fit the $K=1$ and $K=2$ models after excluding each property in turn (see Fig.~\ref{fig:loo}). We find that excluding mass ratio has the largest effect: without it, the $K=1$ and $K=2$ models have nearly equal Bayesian evidence. This can be understood qualitatively from Fig.~\ref{fig:2d_panels}, which shows that the separation between the two populations is particularly strong along the mass-ratio axis. Without information on $q$, the populations overlap quite substantially in the remaining chemical and dynamical properties. This underscores the importance of mass ratio in distinguishing the two populations and providing context for interpreting trends in the other properties. 

Eccentricity and $\rm \Delta [C/H]$ provide the next strongest contributions to the evidence for two components. Excluding either of them weakens the preference for two components, with $\ln B_{21}\approx1.8$ without $e$ and $\ln B_{21}\approx4.2$ without $\Delta[\mathrm{C/H}]$. In contrast, excluding minimum stellar obliquity or semimajor axis has a smaller effect, with two components remaining strongly preferred over one ($\ln B_{21}\approx6.7$ and $\approx6.4$, respectively). For the current sample, this suggests that mass ratio, eccentricity, and atmospheric carbon abundances provide most of the evidence for two distinct underlying populations.

\section{Discussion}

\subsection{Formation channels}
We consider whether the two inferred populations may correspond to distinct formation channels. Qualitatively, the planet-like component of our $K=2$ model shares several characteristics with Jupiter, which has approximately $4\times$ solar carbon enrichment in its atmosphere,\footnote{We use the carbon abundance derived from the Galileo methane measurement \citep{Wong2004}, normalized to the \citet{asplund_Chemical_2009} solar photospheric abundance reference.} a near-circular orbit ($e\approx0.049$) that is inclined by $6.1^{\circ}$ relative to the Sun's equator, a mass ratio of $\approx0.1\%$, and a semimajor axis of 5.2 au. The preferentially low eccentricities of the planet-like population are consistent with formation in a protoplanetary disk, while the atmospheric metal enrichment is suggestive of formation by core accretion \citep{pollack_formation_1996}. Although our analysis uses only carbon abundances, most of the giant planets in our sample also show enrichment in oxygen. Recent studies find sulfur abundances of $\sim2-5\times$ stellar in HR 8799 bcd and AF Lep b \citep{Ruffio2026, Xuan2026, Xuan2026a}, providing evidence for substantial accretion of solids during formation and further supporting a core accretion origin \citep{Ruffio2026}. Companions in the planet-like population generally have higher mass ratios and wider separations than Jupiter, although 51 Eri b and AF Lep b are among the most Jupiter-like young imaged planets in these respects. 

Among these companions, 51 Eri b stands out for its high eccentricity, $e\approx0.57$ \citep{Balmer2026b}, and relatively large minimum stellar obliquity, $\Delta i_{\min}={26^{+21}_{-14}}^{\circ}$ \citep{Bowler2023, Balmer2026b}. \citet{Balmer2026b} present evidence for a candidate inner companion that could have contributed to its high eccentricity through gravitational interactions. More generally, formation by core accretion in a disk need not imply a dynamically cold orbit at the present day, since planet–planet scattering can subsequently excite eccentricities and inclinations \citep{Juric2008, chatterjee_dynamical_2008}. Indeed, Doppler surveys reveal a broad range of eccentricities and stellar obliquities among cold Jupiters at $1$--$10$ au, consistent with dynamical interactions playing a role \citep[e.g.][]{BiddleZhang2026}. As the sample of directly imaged planets grows, this framework can be expanded to test whether metal-enriched companions with dynamically excited orbits form a distinct third component. 

HIP~65426~b ($a\sim62$ au; $m\sim7~\Mj$) presents another interesting case given its ambiguous population membership (Fig.~\ref{fig:memberships}). One possibility is that it formed via core accretion closer to its host star and was later scattered outward \citep{Marleau2019}, but its eccentricity remains too poorly constrained to tell \citep{Blunt2023}. For AB~Pic~b, the model favors the star-like population despite its enhanced [C/H] from \citet{Gandhi2025}. This $\sim13~\Mj$ companion has a wide orbit ($\sim240$ au) with a poorly constrained eccentricity \citep{Bernardi2026}. Hipparcos--Gaia astrometry indicates the presence of an inner companion \citep{Palma2023}, although its inferred mass may be too low to have scattered AB~Pic~b \citep{Lagrange2026}.

Compared to the planet-like component, the star-like component has broader underlying distributions of eccentricity and minimum stellar obliquity (see Fig.~\ref{fig:marginals}), consistent with trends identified in previous work \citep[e.g.][]{bowler_Populationlevel_2020, Bowler2023}. For brown dwarf companions, eccentric and inclined orbits may be established during formation and early evolution through scattering among fragments in a gravitationally unstable disk \citep[e.g.][]{stamatellos_properties_2009,Schib2025}, or from encounters with other stars in the same cluster \citep[e.g.][]{Bate2012, Vorobyov2017}. We note that the narrower $\Delta i_{\min}$ distribution of the planet-like component (Fig.~\ref{fig:marginals}) is strongly influenced by the four HR~8799 planets. When we repeat the fit with only one of the four HR 8799 planets, the planet-like $\Delta i_{\min}$ distribution broadens and overlaps strongly with the star-like distribution. From our sample, the inferred $\Delta i_{\min}$ difference is therefore sensitive to the contribution from this one system. 

Most companions in the star-like component have mass ratios above 2\%, although the two populations overlap in mass ratio. The star-like component also includes 1RXS0342+1216~B and HIP~55507~B, the two companions with masses near or above the hydrogen-burning limit. The inferred $\Delta[\mathrm{C/H}]$ distribution is centered near zero but has considerable scatter. Most of the 16 star-like companions have $\Delta[\mathrm{C/H}]$ consistent with zero within $2\sigma$, including eight analyzed by \citet{Xuan2024b}. Only three (AB Pic b, HD 19467 B, and HD 984 B) differ from zero by more than $3\sigma$ \citep{Gandhi2025,GonzalezPicos2026b,Costes2024}. Some of this scatter may arise from differences among the atmospheric models and retrieval methods used in the literature. Homogeneous atmospheric abundance studies would help determine how much of the scatter reflects real differences in composition rather than systematic differences between analyses.

Taken together, the roughly stellar abundances and orbital distributions of this component are consistent with formation via gravitational fragmentation, either in massive circumstellar disks or in dense molecular cloud cores \citep{Offner2023}. For this population, stellar binaries provide a useful comparison. Wide stellar binaries generally exhibit chemical homogeneity at the $<0.1$ dex level \citep{Andrews2019, hawkins_Identical_2020}. In addition, the stellar binary eccentricity distribution is approximately uniform near 100 au and becomes increasingly weighted toward high eccentricities at wider separations \citep{Hwang2022}. Finally, for stellar binaries with $a\sim3$--$300$ au, \citet{Poon2026} infer a true stellar obliquity distribution peaking at ${17^{+8}_{-5}}^{\circ}$, i.e., moderately misaligned but far from isotropic. This is broadly compatible with the $\Delta i_{\min}$ distribution of our star-like component, although $\Delta i_{\min}$ is only a lower limit on the true obliquity. These qualitative similarities support a star-like formation interpretation, although our analysis does not distinguish between disk fragmentation and molecular cloud core fragmentation.

\subsection{Model Predictions for Individual Companions}
In Fig.~\ref{fig:2d_panels}, we also overplot a few companions not included in the fit. These companions lack one or more of the required properties, most commonly atmospheric abundance measurements. However, their placement in these 2-D projections is informative. For example, $\beta$ Pic d, WISPIT 2 b, TWA 7 b, $\epsilon$ Ind Ab, and RX J0534 b \citep{Gibbs2026, Sutlieff2026, vanCapelleveen2025, Lagrange2025, FerrerChavez2026} are situated closer to the planet-like population. In contrast, companions such as HD 4747 B, DH Tau b, and HD 33632 Ab, which have measured $\Delta[\mathrm{C/H}]\approx0$ \citep{Xuan2022, Xuan2024b, Hsu2024}, lie within the star-like population. 

We can take this a step further and use the $K=2$ model to predict the atmospheric abundances of these companions based on their other measured properties. For $\beta$ Pic d, WISPIT 2 b, $\epsilon$ Ind Ab, and RX J0534 b, the mixture model predicts companion--host abundance differences of $\Delta[\mathrm{C/H}]\sim0.4$--$0.6$ dex. For example, the model predicts $\Delta[\mathrm{C/H}]=0.52^{+0.11}_{-0.14}$ dex for $\beta$~Pic~d and $\Delta[\mathrm{C/H}]=0.50^{+0.12}_{-0.33}$ dex for $\epsilon$ Ind Ab, respectively (predicted 68\% credible intervals). These predictions account for uncertainty in both the population membership and the inferred distributions. They are largely driven by the measured enrichment levels of giant planets in our sample, particularly AF Lep b, HR~8799 bcde, and 51 Eri b, which all have $\Delta[\mathrm{C/H}]\sim0.5$ dex. Recently, \citet{Xuan2026_epsind} reported $\Delta[\mathrm{C/H}]=0.76\pm0.10$ dex for $\epsilon$ Ind Ab, which agrees within $2\sigma$ with the mixture model's prediction. Chemical abundance measurements for the other companions will determine if the trend of atmospheric metal enrichment extends to the broader population of directly imaged giant planets. 

\subsection{Caveats and Limitations}\label{sec:caveats}
We caution that the inferred distributions of mass ratio and semimajor axis (Fig.~\ref{fig:marginals}) are subject to observational selection effects. For example, the peak of the planet-like semimajor-axis distribution near 20 au reflects both the specific sample analyzed in this study and the reduced sensitivity of current high-contrast imaging facilities at closer separations. Similarly, the mass-ratio distribution of the planet-like population peaks at a mass ratio higher than Jupiter's, which partly reflects the relative ease of detecting more massive planets since they are brighter at a given age. Since we do not explicitly account for these selection effects, the inferred distributions should not be interpreted as unbiased estimates of the intrinsic companion populations. 

Because the companion masses in the sample are determined from different methods, systematic differences between dynamical masses and evolutionary model-based masses could affect the inferred mass ratio distributions. Dynamical masses of substellar objects often agree with predictions from evolutionary models \citep[e.g.][]{Dupuy2017, Li2026, Sanghi2026}, although there are notable exceptions which can be caused by unresolved binarity \citep{Cheetham2018, Bowler2021_HD47127, Xuan2024Nature} or remaining inadequacies in the models in certain parameter spaces \citep[e.g.][]{Dupuy2014, Brandt2021}.

The inferred population distributions may also depend on the adopted priors, particularly those on the Beta shape parameters for eccentricity \citep{Nagpal2023}.  Our baseline model adopts the truncated-normal priors recommended by \citet{Nagpal2023}, with $\alpha_k,\beta_k\sim\mathcal{N}(0.69,1)$ restricted to positive values. These priors performed well in their tests with small simulated samples. To test the sensitivity of the results to the prior choices, we repeated the analysis with alternative eccentricity priors and varied the priors on other population parameters. In our tests, two components always remain favored over one, with $\ln B_{21}$ of at least 4.3. However, the shape of the eccentricity distributions and some individual membership probabilities are more sensitive to the priors. For example, adopting log-uniform Beta shape priors reduces the planet-like membership probability of 51~Eri~b from 0.88 to 0.65. 

Another limitation of this study is the relatively limited sample size of 25. The two-component model assigns nine companions to the planet-like population, but four of these are the HR 8799 planets (see Fig.~\ref{fig:memberships}). Therefore, the HR 8799 planets play a significant role in defining the characteristics of the planet-like population. Expanding the sample size of low mass ratio ($q<1\%$) companions would therefore be valuable in confirming the population-level trends. 

\subsection{Comparison with the Brown Dwarf Desert}
Demographic studies suggest that the brown dwarf desert \citep[e.g.][]{MarcyButler2000, Grether2006} can be characterized as a ``mass-ratio desert'' at $\sim2\%$ of the host mass \citep{Duchene2023, KemingZhang2025, VanZandt2026}, and that this desert persists across host types from M dwarfs to B-type stars \citep{Thompson2026}. Recent results from Gaia DR4 further support this picture, where the mass-ratio distribution of companions at $\approx1$--$4$ au shows a minimum at $q\sim2.5\%$ around G9--M1.5 dwarfs (i.e. the ``gold sample'';  \citealt{GaiaDR4Desert2026}). Similarly, \citet{Bowler2026} find that the mean eccentricities show distinct trends on either side of $q\sim2\%$.

Interestingly, for our sample of directly imaged planets and brown dwarfs at $\sim9$--$240$ au, the two inferred mass-ratio distributions intersect at a somewhat lower mass ratio of $q\sim1\%$. This raises the possibility that the transition between planet-like and star-like formation pathways shifts to lower mass ratios at wider orbital separations. However, our relatively small sample and the observational biases discussed above preclude a firm conclusion.

\section{Conclusions}

In this paper, we develop and apply a hierarchical Bayesian mixture model to a sample of 25 directly imaged companions spanning $3-90~\Mj$ in mass and $0.2$--$40\%$ in companion--star mass ratio. We jointly model the companion-host carbon abundance differences, orbital eccentricity, minimum stellar obliquity, semimajor axis, and mass ratio to search for underlying populations. We find that the sample is best described by two populations: one with lower mass ratios, enhanced atmospheric carbon abundances, and preferentially low eccentricities, and another with higher mass ratios, approximately stellar abundances, and broader orbital distributions. We interpret these as planet-like and star-like populations, respectively, consistent with formation through core accretion and gravitational fragmentation.

The Bayesian evidence strongly favors two components over one ($B_{21}\approx980$), although the preference over three components is weaker ($B_{23}\approx3$). The inferred $\Delta[\mathrm{C/H}]$ distributions are centered at $0.52\pm0.07$ dex for the planet-like population and $0.08\pm0.10$ dex for the star-like population. Among the five fitted properties, excluding mass ratio has the largest effect on weakening the preference for two components, followed by eccentricity and chemical abundances. The mass-ratio distributions of the two populations intersect near $q\sim1\%$ (Fig.~\ref{fig:marginals}). 

Beyond the fitted sample, our model predicts carbon enrichment of $\Delta[\mathrm{C/H}]\sim0.4$--$0.6$ dex for several companions with mass ratios below 1\% that currently lack atmospheric abundance measurements. These predictions can be tested with spectroscopic analyses. More generally, homogeneous atmospheric and orbital measurements of companions with mass ratios of $\sim1$--$3\%$ will be useful for testing whether this range marks a transition between planet-like (core accretion) and star-like (gravitational fragmentation) formation pathways. 

Several upcoming observational advances will provide new opportunities to investigate the formation and evolution of planets and brown dwarfs. Gaia DR4 will reveal new companions with orbital and dynamical mass constraints. In parallel, JWST and upcoming instruments such as SCALES \citep{Skemer2022_scales} and HISPEC \citep{Mawet2024_hispec} at Keck, the ongoing upgrades to VLT/SPHERE+ and GPI 2.0 \citep{ Boccaletti2022, Chilcote2024}, as well as new instruments on the ELTs \citep[e.g.][]{Sturm2024, Brandl2026} will expand atmospheric characterization to lower planet masses and smaller separations. Together, these advances will allow extending the framework presented here to a larger and more diverse sample, which could include Jupiter- and Saturn-mass planets across a range of separations and ages. Such future studies may reveal additional structure within the planet-like population, including dynamically excited planets, and help probe whether and how their chemical and orbital properties evolve over time.

\vspace{-1.5\baselineskip}
\begin{acknowledgments}
J.W.X. thanks Amanda Chavez for sharing the HR~8799 orbital constraints prior to publication and Jingwen Zhang and Marvin Morgan for valuable discussions. J.W.X. is grateful for support from the Heising-Simons Foundation 51 Pegasi b Fellowship (grant \#2025-5887).
\end{acknowledgments}


\software{dynesty \citep{speagle_DYNESTY_2020}}

\appendix
\onecolumngrid

\FloatBarrier
\section{Applying the mixture model to simulated data}\label{app:sims}
\begin{figure*}[ht!]
    \centering
    \includegraphics[width=0.9\textwidth]{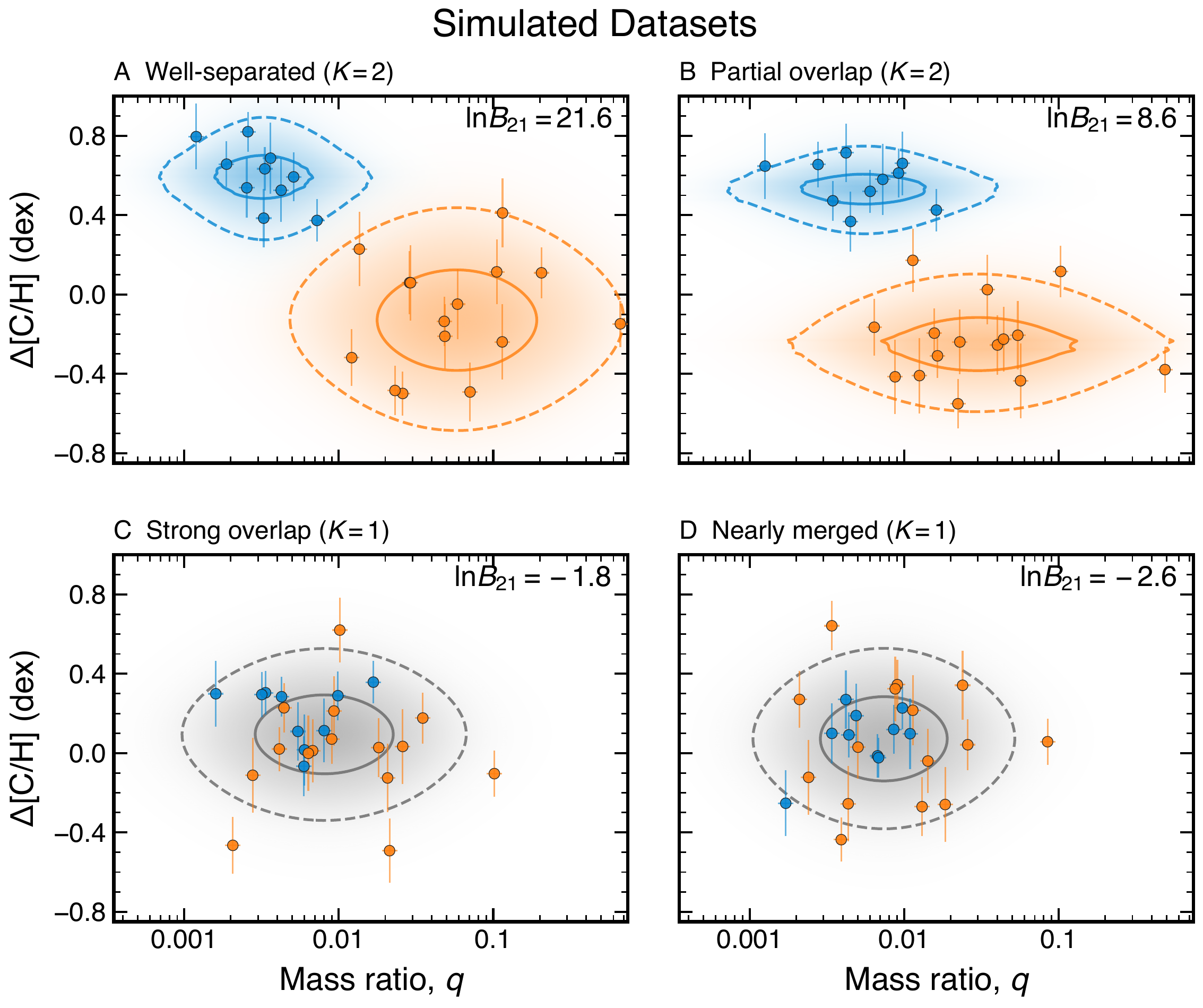}
    \caption{Fitted population distributions for four simulated samples of 25 companions. Blue and orange points indicate the true, injected component memberships. The color shading shows where companions are expected to lie according to the fitted underlying population distributions, with darker shading indicating higher probability density. Solid and dashed contours enclose regions containing 39.3\% and 86.5\% of each component's projected probability. The preferred number of components and $\ln B_{21}$ are indicated in each panel.}
    \label{fig:simulation_validation}
\end{figure*}

Fig.~\ref{fig:simulation_validation} shows the four simulated samples projected onto the $\Delta[\mathrm{C/H}]$--$q$ plane. While only two properties are shown, the model fits all five properties. As the simulated populations become more similar from panels A to D, the fitted distributions increasingly overlap and the evidence for two components decreases. The hierarchical Bayesian mixture model favors $K=2$ for cases A and B, but $K=1$ for cases C and D.

\begin{figure*}[ht!]
    \centering
    \includegraphics[width=0.9\textwidth]{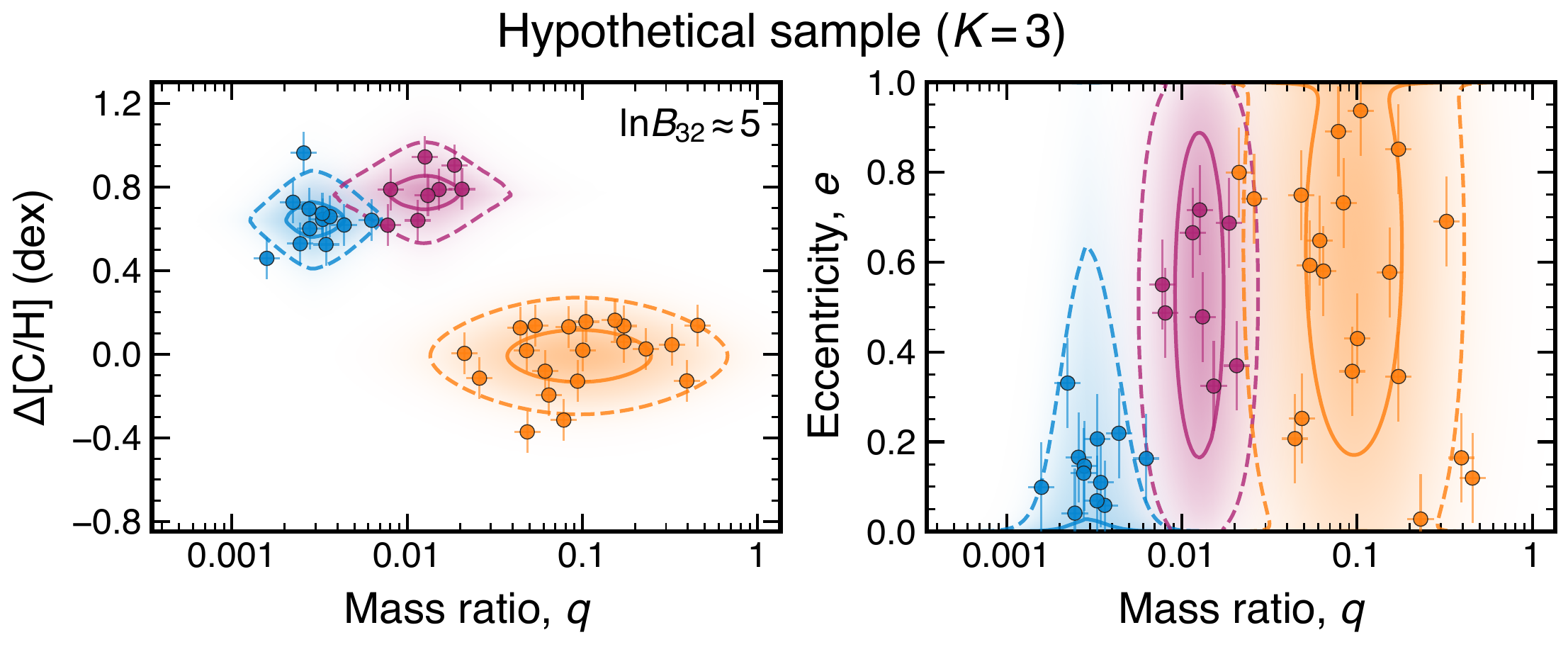}
    \caption{Simulated sample of 40 companions drawn from three populations, shown in $\Delta[\mathrm{C/H}]$--$q$ and $e$--$q$. Blue and purple points indicate carbon-enriched planets on low-eccentricity and more eccentric orbits, respectively, while orange points indicate star-like companions.}
    \label{fig:k3_mock}
\end{figure*}

Fig.~\ref{fig:k3_mock} shows a different simulated sample with three underlying components ($K=3$). Motivated by 51 Eri b, we added a third population of carbon-enriched planets on more eccentric orbits. We adopt uncertainties of $0.10$ in $e$, $0.10$ dex in $\Delta[\mathrm{C/H}]$, $7^\circ$ in $\Delta i_{\min}$, $0.05$ dex in $\log_{10}(a/\mathrm{AU})$, and $0.075$ dex in $\log_{10}q$. For the realization shown, $K=3$ is favored over $K=2$ ($\ln B_{32}\approx5$). Gaia DR4 and DR5, combined with dedicated orbital monitoring and spectroscopic characterization, could provide the larger samples needed to test whether such a population exists.

\onecolumngrid
\clearpage

\FloatBarrier
\section{Membership Probabilities for the Two-Component Model}\label{app:memberships}

\begin{figure}[ht!]
    \centering
    \includegraphics[width=0.5\textwidth,height=0.76\textheight,keepaspectratio]{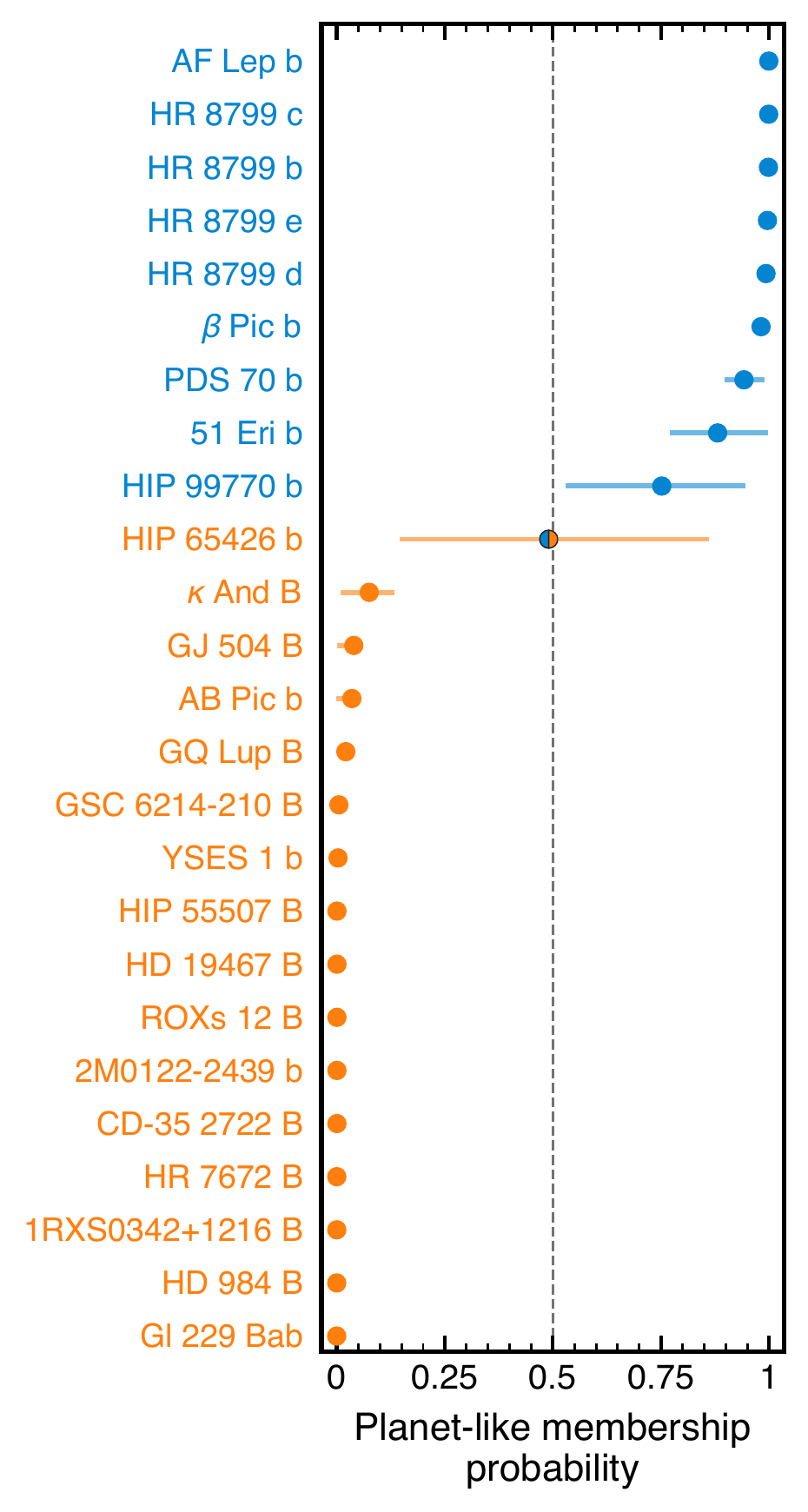}
\caption{Planet-like membership probabilities for the 25 companions in the $K=2$ model, ordered from highest to lowest. Circles show the posterior mean probabilities, and horizontal bars indicate the central 68\% credible intervals. The dashed line marks equal membership probabilities.}  
\label{fig:memberships}
\end{figure}

Fig.~\ref{fig:memberships} shows the planet-like membership probabilities for all 25 companions inferred from their five chemical and dynamical properties. Most companions have a strong preference for one of the two populations, while HIP~65426~b has nearly equal probabilities of belonging to either population. The credible intervals account for uncertainty in the inferred population parameters (Table~\ref{tab:priors}).

\clearpage

\bibliography{main}{}
\bibliographystyle{aasjournalv7}

\end{document}